\documentclass[10pt,twocolumn]{article}
\pdfoutput=1
\usepackage[T1]{fontenc}
\usepackage[utf8]{inputenc}
\usepackage[letterpaper,margin=0.75in]{geometry}
\usepackage{newtxtext}
\usepackage{amsmath}
\usepackage{newtxmath}
\usepackage{microtype}
\usepackage{graphicx}
\usepackage{xcolor}
\usepackage{booktabs}
\usepackage{array}
\usepackage{tabularx}
\usepackage{flafter}
\usepackage[font=small,labelfont=bf]{caption}
\usepackage[numbers,sort&compress]{natbib}
\usepackage{authblk}
\usepackage{xurl}
\usepackage[colorlinks=true,allcolors=blue!50!black]{hyperref}
\hypersetup{pdftitle={Silent Mixed-Record Linkage in Network Security Telemetry: Packet-Truth Evaluation of Flow and Alert Correlation Under Observability Contracts},pdfauthor={\"Ozkan Canay, Cem \"Ozkurt, Fatmir Garri}}

\title{\bfseries Silent Mixed-Record Linkage in Network Security Telemetry: Packet-Truth Evaluation of Flow and Alert Correlation Under Observability Contracts}
\author[1]{Özkan Canay\thanks{Corresponding author: \href{mailto:canay@sakarya.edu.tr}{canay@sakarya.edu.tr}. ORCID: Özkan Canay, \href{https://orcid.org/0000-0001-7539-6001}{0000-0001-7539-6001}; Cem Özkurt, \href{https://orcid.org/0000-0002-1251-7715}{0000-0002-1251-7715}; Fatmir Garri, \href{https://orcid.org/0009-0005-6762-6846}{0009-0005-6762-6846}.}}
\author[2]{Cem Özkurt}
\author[3]{Fatmir Garri}
\affil[1]{Department of Information Systems and Technologies, Faculty of Computer and Information Sciences, Sakarya University, Sakarya 54050, Türkiye}
\affil[2]{Department of Data Science and Analytics, Faculty of Computer and Information Sciences, Sakarya University, Sakarya 54050, Türkiye}
\affil[3]{Department of Information Technology, Sakarya University of Applied Sciences, Sakarya 54050, Türkiye}
\date{}

\begin{document}
\maketitle

\begin{abstract}
\noindent Network monitoring and security operations routinely join flow-export records with intrusion-detection alerts and treat a single surviving match as a same-session label. Export interfaces leave cross-source session identity to implementations, so identifier reuse, clock declarations, network address translation (NAT), export windows, and sessionization can make one exported record compatible with several packet histories. This study measures that failure under packet-owner truth fixed before export. A preregistered benchmark crosses 12 mechanism arms, 12 pseudorandom seeds, two Suricata versions, and two independently implemented exporter stages, and applies four truth-blind linkage rules to 3,456 generator-side pairs in 576 toolchain invocations. For every exported record, packet counts derived from the private packet ledger agree with the exporters' own counts, supporting the reconstructed record membership. Unsafe joins were silent; multiplicity abstention never occurred, and in five unsafe arms every singleton accepted by declared-contract linkage was mixed or wrong. An interval-freshness guard mainly exchanged coverage for abstention, leaving those five accepted-case rates at 1.0 while abstaining on 206 content-correct pair-level feed draws. The two exporter stages agreed on every outcome and selected generator session, yet closed the target record at different times for 432 pairs. An enterprise-firewall audit and a public-testbed stress test show the practical relevance of reuse and export-window sensitivity without being pooled with the controlled results. The frozen benchmark gives exporter, collector, and correlator operators a regression test that separates observed uniqueness, same-session truth, and implementation agreement at the outcome and record layers.

\end{abstract}

\section{Introduction}
\label{sec:introduction}

Network monitoring and security operations routinely join flow-export records, intrusion-detection alerts, firewall events, and inventory data before any correlation, detection, or learning step. A join that returns exactly one candidate is often treated as a confident label. That inference is unsafe when exported records do not expose enough information to distinguish sessions. Identifier reuse, network address translation (NAT), clock declarations, exporter windows, and sessionization policies can all make several packet histories observationally compatible with one exported record. The result can be a \emph{silent mixed-record linkage}: the join is unique in the observed tables but its fields originate from different ground-truth sessions. Once such a record is converted into a training label, incident edge, or enriched alert, the ambiguity is hidden from every downstream component. The question is therefore one of network management as much as of security analytics, because the information that could disambiguate the join is decided at the exporter and collector interfaces.

This failure is not ordinary label noise. A mislabeled row perturbs a defined target; an observationally underdetermined join can create a different target while preserving the appearance of determinism. Dataset-curation and contamination studies show that label provenance and construction choices can dominate apparently strong predictive results \cite{refCroft2022NoisyLabels,refTran2022DataCuration,refMedinaArco2024Contaminated}. Standard train-test separation cannot repair a response variable attached to the wrong session. The validity question therefore precedes model choice and asks whether the two accepted records refer to the same temporal event under the evidence actually exported.

The risk is particularly acute in security telemetry, where standards deliberately permit implementation choices and collection pipelines may omit the fields needed to adjudicate identity. IPFIX specifies an extensible export protocol rather than a universal session-identity contract \cite{refRFC7011}; syslog standardizes message transport without guaranteeing cross-source entity semantics \cite{refRFC5424}. A numeric identifier may be meaningful only within a device namespace, may recur after a session ends, or may be missing. A flow exporter can rotate or terminate records differently from another implementation, and a threat export can cover a wider interval than the traffic file to which it is joined. Two implementations can each conform to these specifications and still export different evidence about the same traffic, so conformance does not by itself settle identity. A defensible study must therefore distinguish what the collection contract declares, what the records reveal, and what packet-level truth establishes.

Prior flow-anomaly and intrusion-detection research has shown both the value of flow telemetry and the cost of false negatives \cite{refDuffield2009,refFicke2019,refSperotto2010}. In network telemetry and appliance management, recent studies explore device logs for switch anomaly detection \cite{refNam2025} and generalized frameworks for middlebox observation \cite{refPournaghshband2026}. Security-event correlation systems similarly combine heterogeneous evidence for ranking, enrichment, and incident reconstruction \cite{refKotenko2022EventCorrelation,refLevshun2023AIEventCorrelation,refLee2022SIERRA}. These systems depend on meaningful upstream linkage even when linkage itself is not their main object of study. If one observed singleton silently mixes sessions, a later detector can be internally correct for a scientifically invalid unit.

Record-linkage research treats correspondence as an evidence-bounded decision rather than exact equality on one field. Classical, temporal, and Bayesian formulations represent non-links, possible links, evolving attributes, and one-to-one constraints \cite{refFellegiSunter1969,refElmagarmid2007Duplicate,refLi2011Temporal,refSadinle2017}. Incomplete-database work also distinguishes answers entailed by available information from answers that vary across unknown completions \cite{refRazniewski2011Completeness}. These foundations motivate abstention but do not directly answer a narrower systems question. When network-observation pipelines emit apparently compatible singletons, can scientific outcome agreement conceal differences in the underlying record surface, and can a rule that checks declared collection contracts prevent unsafe acceptance?

The study answers that question with a controlled packet-truth audit of observability contracts. Packet-level nonces and session boundaries establish truth before four truth-blind linkage rules see the exported tables. Twelve arms isolate clock calibration, understated collision windows, export-boundary displacement, export-window omission, NAT freshness states, identifier reuse, transmission control protocol (TCP) and user datagram protocol (UDP) sessionization surfaces, and a unique control. Two fixed Suricata versions and two independently implemented exporter stages expose version/configuration and exporter-surface variation within a shared collection and decoding family. Exact counts use generator-side pairs within seed-arm cells, while uncertainty analyses retain the shared seed clusters; the 55,296 repeated rule, version, and pipeline observations are never treated as independent cases. This design turns a normally hidden label-construction assumption into a measurable systems object.

Experimental arms function as falsification tests over selected mechanisms. They determine whether a linkage rule fails under frozen, constructed observation contracts, whether the failure is visible in its output class, and how guarding changes accepted risk and correct coverage. The tested guard is a feed-eligibility policy that checks an interval's freshness attestation before applying declared-contract linkage. The experiment measures what that coarse information permits under an explicitly constructed feed process, including content-correct and content-unknown cases. The full run quantifies the resulting coverage cost and shows which unsafe singletons survive the check. Its value is an auditable safety-coverage account for this policy, with the mechanism and denominator behind each rate made explicit.

An adequate evaluation must consequently preserve more than the final label. It must retain the candidate-set size, the selected record identity, the exporter surface, the contract state, the private truth category, and every denominator used for safety or coverage. The same evidence chain must record failed runs and retry criteria so that infrastructure recovery cannot become an outcome-conditioned analysis choice. These requirements turn silent linkage assumptions into inspectable experimental objects and make negative results auditable even when all implementations return the same category.

Three evidence layers are kept separate. The controlled experiment supplies packet truth and direct evidence for the constructed mechanisms. A restricted operational firewall audit supplies a real example of identifier reuse and export-window asymmetry without packet-level adjudication. A public AIT testbed stress test supplies external mechanism triangulation under injected reuse and retention loss \cite{refLandauer2023Maintainable,refLandauer2024AITADS}. Their rows, prevalences, and endpoints are never pooled. Agreement across layers supports the plausibility of the problem, whereas only the preregistered experiment supports the exact arm-level rates reported here.

This study addresses three research questions:

\begin{itemize}
  \item \emph{RQ1:} Under which observability-contract violations do common truth-blind rules accept mixed or wrong singletons, and do they expose ambiguity through multiplicity?
  \item \emph{RQ2:} Does a declaration-aware guard reduce unsafe acceptance, or primarily exchange accepted coverage for abstention?
  \item \emph{RQ3:} At which layer do the tested Suricata versions and exporter-stage implementations agree, and how do pair-level assumptions and seed clustering limit inference from that agreement?
\end{itemize}

The contributions are:

\begin{itemize}
  \item a preregistered, executable packet-truth audit that crosses 12 mechanism arms, 12 seeds, two fixed Suricata versions, two independently implemented exporter stages, and four linkage rules;
  \item a six-outcome taxonomy that separates correct, mixed, wrong, unresolved, multiplicity-abstained, and contract-abstained decisions, making silent singleton failures directly measurable;
  \item a bounded negative result for declaration-aware guarding, showing with exact counts that an interval-level freshness attestation removed correct coverage and reduced accepted-case risk only slightly, and only where it was coupled to hazardous mappings;
  \item a layered implementation-diversity audit that separates outcome agreement from selected-session membership and record-surface identity; and
  \item a frozen evidence chain with outcome-blind retry control, independent recomputation of every decision and endpoint, an exporter packet-count consistency check of record membership, exact and seed-cluster summaries, and claim boundaries tied to the measured units.
\end{itemize}

Together, these elements establish a testable account of when an observed singleton ceases to support same-session identity. The audit couples packet-level truth with explicit observation contracts, measures the guard's safety-coverage behavior, and reports agreement separately at the outcome, selected-session, and record-surface layers.

The remainder of this paper is organized as follows. Section~\ref{sec:related-work} positions the problem against flow telemetry, event correlation, record linkage, and dataset validity. Sections~\ref{sec:methods} and \ref{sec:experimental-design} define truth separation, mechanisms, endpoints, and run controls. Section~\ref{sec:results} reports the controlled results; Section~\ref{sec:triangulation} then relates them to the restricted firewall audit and public-testbed stress evidence. Section~\ref{sec:discussion} develops the implications for telemetry linkage and reproducible security analytics.

\section{Related Work}
\label{sec:related-work}

\subsection{Targeted screening and comparison set}

The literature review used a targeted rather than systematic design. Saved scholarly-search exports, full texts, and publisher records were screened for work on packet-flow mapping, event-case correlation, firewall and security-alert analysis, entity-resolution evaluation, telemetry standards, and dataset construction. Foundational sources were checked separately from the 2019--2026 comparison set. A record was retained when its bibliographic identity was verified and its data, linkage unit, reported result, and remaining validity question could be distinguished from the present study. The 12-study peer-reviewed journal core is ordered chronologically in Table~\ref{tab:recent-studies}; the closest comparators outside that core, including conference papers and additional journal studies, are synthesized in the chronological prose that follows.

\begin{table*}[t]
\centering
\caption{Chronological comparison of recent peer-reviewed journal studies and the packet-truth identity question addressed here.}
\label{tab:recent-studies}
\begingroup
\setlength{\tabcolsep}{2pt}
\scriptsize
\begin{tabular*}{\textwidth}{@{\extracolsep{\fill}}p{0.115\textwidth}p{0.145\textwidth}p{0.175\textwidth}p{0.24\textwidth}p{0.275\textwidth}@{}}
\toprule
Study & Setting / aim & Approach & Reported result & Difference here \\
\midrule
Apruzzese et al., 2022 \cite{refApruzzese2022CrossEval} & Cross-dataset NIDS evaluation & Multiple learning systems and datasets & Models that were strong in-domain often weakened across environments and corpora. & Validates row identity within each dataset before testing transfer across datasets. \\
Bayomie et al., 2023 \cite{refBayomie2022EventCase} & Event-case correlation for process mining & Probabilistic optimization with process and data constraints & Correlation quality improved across evaluated event logs and process settings. & Measures mixed/wrong singleton outcomes and guard behavior on exporter-created records. \\
Levshun and Kotenko, 2023 \cite{refLevshun2023AIEventCorrelation} & AI-based security-event correlation & Survey and taxonomy of correlation models and challenges & The review identified heterogeneous evidence and correlation quality as central design concerns. & Makes one upstream identity premise directly falsifiable with packet-owner truth. \\
Asad et al., 2024 \cite{refAsad2024IDSDiversity} & Snort-Suricata alert diversity & Exact and relaxed alert identity using time, addresses, and ports & Low exact overlap was explained partly by timestamp and source-port differences. & Audits traffic-record session identity and distinguishes outcome from record-surface agreement. \\
Komadina et al., 2024 \cite{refKomadina2024} & Industrial firewall-log anomaly detection & Supervised and unsupervised learning with aggregation analysis & Aggregation and model choice changed anomaly-detection behavior on firewall data. & Adjudicates a cross-export identity target instead of a label supplied or injected in one stream. \\
Sheeraz et al., 2024 \cite{refSheeraz2024SIEM} & Multi-layered SIEM attack detection & Correlation-engine architecture across heterogeneous security events & Layered correlation improved the representation of multi-stage attacks. & Tests whether an upstream correlation edge denotes the same packet session. \\
Pinto et al., 2025 \cite{refPinto2025Datasets} & NIDS dataset construction & Structured review of tools, processes, and features & Dataset generation and preprocessing choices were identified as validity determinants. & Supplies an executable packet-truth audit of one specific upstream construction failure. \\
Flynn and Olukoya, 2025 \cite{refFlynn2025Logs} & Malicious activity in semi-structured logs & Approximate-matching digests with machine learning & Approximate matching exposed related malicious log content despite format variation. & Tests session correspondence across exports rather than textual similarity within logs. \\
Baldoni and Battisti, 2025 \cite{refBaldoni2025PCA} & Prompt network anomaly detection & One-second traffic histograms with unsupervised PCA & Short-window representation supported rapid anomaly detection on public traffic. & Perturbs export windows and adjudicates whether the resulting linked row is the same session. \\
Landauer et al., 2026 \cite{refLandauer2026CAMLDS} & Reproducible multi-source attack manifestations & Temporal isolation of attack-step logs and alerts across 18 sources & Seven scenarios covered 81 techniques; the LLM case study reached Top-10 recall for 67.2\% of steps. & Audits exporter session linkage, packet ownership, and guard safety rather than attack-step interpretation. \\
Moila and Velempini, 2026 \cite{refMoila2026} & NGFW malware detection at the edge & Threat-text features with soft-voting classifiers & The evaluated pipeline supported malware detection from firewall-oriented features. & Treats threat and traffic correspondence as the target of validation rather than a supplied feature row. \\
Shaukat et al., 2026 \cite{refShaukat2026GCN} & Multi-step attack correlation & Graph convolution over events and attack knowledge & Graph correlation supported multi-step detection across the evaluated security datasets. & Tests whether the upstream event edge denotes the same packet session before graph propagation. \\
\bottomrule
\end{tabular*}
\endgroup
\begin{minipage}{\textwidth}
\footnotesize\itshape\noindent
Notes. AI, artificial intelligence; NIDS, network intrusion detection system; SIEM, security information and event management; PCA, principal component analysis; NGFW, next-generation firewall; LLM, large language model.
\end{minipage}
\end{table*}

Across the journal core, the reported detection, correlation, and dataset-construction results address questions other than whether a selected record preserves packet-session identity. The comparison makes that distinction explicit and frames the flow-mapping and uncertain-case studies discussed next.

\subsection{Foundational linkage and flow mapping}

Flow records permit scalable traffic measurement by compressing packet histories, but the resulting identity depends on exporter timeouts, rotation, and sessionization. Duffield et al. mapped Snort alerts to flows with a five-tuple and an alert interval for flow-level detection \cite{refDuffield2009}. Sperotto documented clock skew, active-timeout flow splitting, tuple reuse, and the need to regroup flow records into sessions \cite{refSperotto2010}. These sources establish both the utility of tuple-time linkage and the mechanisms that can make it ambiguous. IPFIX and syslog standardize extensible export and message transport, respectively, without creating a universal cross-source session-identity guarantee \cite{refRFC7011,refRFC5424}. The open question is therefore not whether tuple and time are useful, but whether the surviving exported evidence is sufficient to identify the packet-owning session.

\subsection{Tuple-time mapping and uncertain case identification}

Ficke et al. made the mapping operational, requiring packet fields to match a flow's five-tuple and packet time to fall within the flow interval, after which the same link transferred both ground truth and alerts for false-negative diagnosis \cite{refFicke2019}. Their case study found substantive detector causes, but the packet-flow correspondence was an input to the diagnosis rather than an independently adjudicated outcome. Helal and Awad then correlated unlabeled process events online through complex event processing on the Esper engine, assigning each event zero or more case identifiers with associated probabilities and evaluating the approach on real-life event logs and a synthetic log \cite{refHelalAwad2020}. Pegoraro et al. reconstructed mobility-app sessions from click events with neural aggregation and expert interpretation \cite{refPegoraro2022UncertainCase}. Together, these studies establish missing identity as an inference problem. The present study examines a different truth object, asking whether records emitted by security exporters remain internally coherent across known packet sessions.

The closest network-management precedent evaluates cross-source flow linkage directly. \v{S}pa\v{c}ek et al. correlated web-server events with IPFIX flows on campus traffic by matching addresses, ports, and the server name within an earliness and lateness window, scored each relation by its cardinality, and took the full-feature correlation at the error-minimizing window as the reference set \cite{refSpacek2022EventFlow}. Under that scoring, a one-to-one match counts as correct by construction. The same study found that connections reusing addresses and ports were aggregated into one flow record and mitigated this by terminating a record on a second TCP synchronize (SYN) segment. The present study measures the error class that a cardinality-based evaluation cannot observe, namely a unique join that is mixed or wrong under packet-owner truth fixed before export.

Bayomie et al. advanced event-case correlation with probabilistic optimization constrained by process and data knowledge \cite{refBayomie2022EventCase}. This is methodologically close to the present concern because it rejects the shortcut that one observed key necessarily defines a case. The difference lies in the truth object and intervention. The present study generates packet-owned sessions first, manipulates clock, reuse, NAT, window, and sessionization contracts, and then observes whether transparent rules emit a correct, mixed, wrong, unresolved, or abstained result. Its purpose is to expose the failure surface on which a later probabilistic or graph correlator would operate.

\subsection{Linkage evaluation, alert diversity, and dataset validity}

Binette et al. warned that biased pairwise evaluation on benchmark datasets can yield optimistic precision estimates and reverse system rankings \cite{refBinette2024EntityResolutionEvaluation}. Asad et al. compared Snort and Suricata alerts using exact and relaxed alert identities and found that timestamp and source-port differences helped explain low exact overlap \cite{refAsad2024IDSDiversity}. Their result demonstrates that seemingly minor identity fields alter cross-tool agreement. These findings motivate two choices here. The generator-side pair is the inferential unit, and implementation agreement is reported separately for categorical outcome, selected generator session, and pre-linkage record surface.

Recent security-data work broadens the validity context. Reviews and reproducible-dataset studies identify generation, preprocessing, versioning, and traceable transformation as determinants of what a security evaluation can claim \cite{refLandauer2023Maintainable,refPinto2025Datasets,refStubbe2025Reproducible}. CAM-LDS temporally isolates manifestations of attack steps across 18 host- and network-based sources, while firewall-, log-, and graph-based studies show the analytic value of enriched telemetry for classification and multi-step detection \cite{refLandauer2026CAMLDS,refFlynn2025Logs,refBaldoni2025PCA,refMoila2026,refShaukat2026GCN}. Together, these contributions establish increasingly rich downstream evidence while leaving the packet-session identity of upstream selected traffic, threat, or alert records unadjudicated.

Dataset-quality and cross-dataset research likewise documents noisy labels, contamination, duplicate samples, and environment sensitivity \cite{refCroft2022NoisyLabels,refTran2022DataCuration,refMedinaArco2024Contaminated,refApruzzese2022CrossEval,refCantone2024CrossDataset}. Such checks can reveal a poor label after construction, but they cannot reconstruct a session that was silently mixed before the analytic table existed. Vendor field documentation is also necessary but insufficient, since it defines log semantics without adjudicating packet ownership after identifier reuse, NAT, timing error, or export truncation \cite{refPaloAltoThreatLogFields,refPaloAltoSessionEndReasonThreat}.

\subsection{Firewall analytics and cross-source correlation}

Firewall and security-appliance studies demonstrate the analytic value of exported records without testing the cross-export identity premise addressed here. Network-traffic anomaly detection established an early deep-learning use case \cite{refFotiadou2021}; subsequent studies classified web attacks and Internet-firewall actions from firewall-oriented records \cite{refDawadi2023WAF,refRahman2023}. More recent comparisons and explainable systems evaluate firewall actions, log anomalies, and operator-facing decisions with several learning families \cite{refEfeoglu2024,refBairwa2025,refFatima2025}. Komadina et al. further compared aggregation and model choices for industrial firewall-log anomaly detection \cite{refKomadina2024}. In these settings, the learning unit is supplied by one stream or by an already assembled table. The studies show what can be learned from firewall-derived rows, but they do not establish that an identifier-based join between a traffic export and a threat export denotes the same packet session.

Cross-source security information and event management (SIEM) and event-correlation systems are closer to this boundary. Integrated architectures that pair SIEM with intrusion detection systems (IDS) or with software-defined networking (SDN) combine heterogeneous evidence for live or real-time analysis \cite{refMuhammad2023SIEMIDS,refSebbar2023SDNSIEM}, and SIEM+ adds machine-learning anomaly detection to that pipeline \cite{refPage2024SIEMPlus}. Sheeraz et al. used a layered correlation architecture to represent multi-stage attacks across heterogeneous security events \cite{refSheeraz2024SIEM}. Later work predicts security events from multi-instance traffic representations, maps alerts to MITRE ATT\&CK, or correlates event logs for multi-step attacks \cite{refZhang2025Bag2image,refTalpur2025MITRE,refShaukat2026EventLog}. These systems seek useful grouping or context after records have been produced. The present study evaluates a prior condition, namely whether a candidate correlation edge is true at packet-session level. A model can process an edge consistently while still propagating a wrong or mixed upstream correspondence.

Broader intrusion-detection research reinforces the distinction between constructing an analytic unit and learning from one. Survey and dataset work organize data-driven network intrusion detection system (NIDS) methods and provide realistic Internet of Things (IoT) and Industrial IoT (IIoT) corpora \cite{refChouJiang2021,refFerrag2022EdgeIIoTset}; recent studies improve imbalanced or zero-day flow detection and compare model families across tabular security data \cite{refToure2024ZeroDayComNet,refTelikani2024CostSensitiveIoT,refZoppi2024}. These contributions address representation, class imbalance, model selection, and detection performance after the observation table exists. Here, construction of the cross-export unit is itself the outcome under audit. A stronger downstream learner cannot recover session identity that table construction has already conflated.

\subsection{Unresolved packet-truth question}

Across this chronology, prior work provides tuple-time mapping, cardinality-based evaluation of event-flow correlation, explicit uncertainty, probabilistic case inference, alert-identity sensitivity, entity-centric evaluation, and reproducible multi-source datasets. The unresolved combination is a controlled packet-truth test that can (i) detect a singleton assembled from incompatible sessions, (ii) measure whether a declaration-aware guard improves safety or merely removes coverage, and (iii) separate agreement of outcomes from agreement of selected sessions and record surfaces. The present design addresses that combination with 12 mechanism arms, two fixed Suricata versions, two independently implemented exporter stages, four transparent rules, and a six-way outcome taxonomy. Safe controls show when the exported contract is informative; adversarial arms identify where apparent certainty fails. The resulting rates remain conditional on those constructed mechanisms and their stated denominators.

These predecessors define the components against which the present contribution is evaluated. The present experiment connects their mapping, uncertainty, and evaluation concerns through packet-owner adjudication of cross-telemetry singletons. Packet-owned sessions are fixed before export, the observation contract is manipulated without exposing truth to the rules, and safety, coverage, multiplicity visibility, selected-session agreement, and record-surface agreement are read from the same frozen evidence chain. The measured contribution is the joint account of these failure and agreement layers under controlled observation contracts. This design preserves the utility of prior mapping methods while identifying the conditions under which an apparently unique output ceases to denote one session.

\section{Methodology}
\label{sec:methods}

\subsection{Frozen design and study unit}

The study was frozen in the project-local preregistration before the full compute run. The design specifies 12 numeric pseudorandom-number-generator (PRNG) seed identifiers (20260901--20260912), 12 arms, two fixed Suricata versions (T1 and T2), two exporter-stage implementations (F1 and F2), and four linkage rules. Each seed-arm cell produces one packet pool containing 24 generator-side pairs and two packet captures, for 144 pools, 3,456 unique pairs, and 288 packet captures. Every pool is processed by each Suricata version and flow pipeline, yielding 576 toolchain invocations: 144 for each of T1, T2, F1, and F2.

Exact counting uses the unique generator-side pair as its unit. Each pair is evaluated repeatedly across rules, engines, and pipelines, and pairs within a seed share generation structure. The resulting 55,296 decision rows are useful for exact reconciliation but do not increase the independent sample size. Primary arm-level tables collapse identical engine/pipeline outcomes and report the 288 unique pairs per arm. Uncertainty analyses retain 12 seed clusters and distinguish conditional pair-level bounds from cluster-level inference.

\begin{figure*}[t]
\centering
\includegraphics[width=\textwidth]{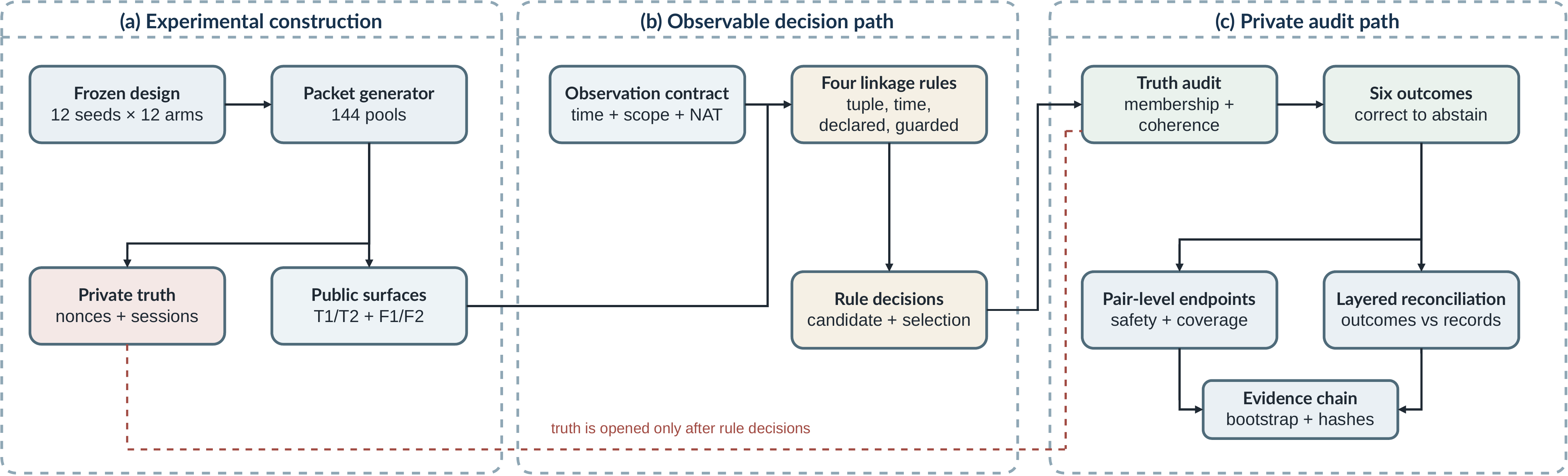}
\caption{Preregistered truth-separation and linkage-audit workflow.}
\label{fig:benchmark-workflow}
\end{figure*}

Separation between private packet truth, public observation surfaces, truth-blind linkage, and the evidence audit is summarized in Figure~\ref{fig:benchmark-workflow}. It is enforced in the generated corpus and in the analysis interfaces rather than added only at reporting time.

This workflow enforces one-way information flow during linkage. Public threat and traffic surfaces, together with the declared contract, feed the four rules; packet nonces and true session membership remain private until evaluation. The audit then assigns the six-way outcome, reconciles implementation layers, and summarizes exact pair results and seed-cluster uncertainty.

\subsection{Ground truth and observability contracts}

The generator embeds nonces and explicit session membership in private truth records. Linkage rules never receive these fields. Each public pool instead contains a contract document, two threat tables, and two traffic tables. The private evaluator determines whether the selected traffic record belongs to the intended session and whether its constituent packet evidence is internally coherent.

Truth construction distinguishes record membership from record content. A selected record is correct only when it belongs to the intended session and its contributing packet evidence remains coherent; a record that combines packets of the intended session with packets of another true session is mixed even if its tuple, identifier, and timestamp are individually plausible. This definition prevents a permissive field-level match from certifying an entity that does not exist in the private packet ledger.

Flow exporters do not emit packet identities, so record membership is reconstructed from the private packet ledger. A traffic record $r$ with directed five-tuple $k(r)$ and exported interval $[a_r, b_r]$ receives the set $T(r)$ of generator sessions whose post-translation tuple equals $k(r)$ and that sent at least one forward packet in the traffic capture within $[a_r - 2\,\mathrm{ms},\, b_r + 2\,\mathrm{ms}]$. The reconstruction relies on three properties of the generated setting: every captured packet belongs to a ledgered generator session, a flow record aggregates the packets of its key over its exported interval, and record timestamps derive from the capture clock.

A mixed record is therefore a legitimate aggregate under the exporter's flow definition, formed when one key and its timeouts span two generator sessions; the unsafe step is the assumption that one flow record denotes one session. As a check against a source that the reconstruction never reads, the per-record packet counts reported by both exporter stages equal the ledger packet counts within the same key and interval for all 23,040 exported records, including the 1,440 mixed records, and each of the 53,064 traffic-capture packets lies within exactly one record per pipeline. This agreement is consistency evidence for the reconstruction, not a per-packet observation of exporter aggregation.

The contract records time declarations, address/port orientation, NAT freshness, export-window scope, and sessionization assumptions. A contract can be internally consistent, deliberately understated, stale, or incomplete according to the arm. This distinction is essential because a rule that follows an incorrect declaration can be deterministic and contract-compliant while still selecting the wrong ground-truth session.

T1 and T2 are fixed configurations of Suricata 7.0.17 and 8.0.6, respectively. Their comparison measures version/configuration stability within one threat-engine family. F1 exports through \texttt{nfpcapd}/\texttt{nfdump}, and F2 uses the independently implemented \texttt{softflowd} 1.1.1 exporter (source commit 222999d). Exporter settings are arm-specific rather than study-wide: reuse gap uses F1 active/inactive timeouts of 300/1 s and F2 \texttt{maxlife=300}; export-boundary displacement and export-window omission use 300/1 s and \texttt{tcp=1}; combined stress uses 1/1 s and \texttt{maxlife=300}; both sessionization arms use 1/60 s and \texttt{maxlife=1}; and the other six arms use 300/60 s and \texttt{maxlife=300}. F1 retains a 60 s rotation window, while F2 exports IPFIX version 10 with millisecond timestamps. Both public flow surfaces use the \texttt{nfdump} 1.7.3 collection and decoding suite (\texttt{nfcapd}/\texttt{nfdump}); \texttt{nfpcapd} is specific to F1. The exporter comparison therefore measures exporter-stage diversity within a shared downstream collection and decoding family. The study asks separately whether these tested surfaces agree on the six-way linkage outcome and whether they expose the same selected record surface.

\subsection{Mechanism arms}

The falsifiable purpose of each arm is stated in Table~\ref{tab:arms}. The design includes safe controls, mechanisms that create a false fresh appearance, mechanisms that remove an otherwise valid record from the export window, and sessionization surfaces whose exported record boundaries can differ without changing the linkage outcome.

\begin{table*}[t]
\caption{Controlled mechanism arms and their intended observability stress.}
\label{tab:arms}
\centering
\footnotesize
\begin{tabularx}{\textwidth}{@{}p{0.19\textwidth}Xp{\dimexpr0.49\textwidth-5.88\tabcolsep\relax}@{}}
\toprule
Arm & Contract or surface perturbation & Falsifiable target \\
\midrule
Clock calibrated & Correct clock declaration & Safe positive control \\
Clock-understated collision & Same-tuple collision; half of the drawn skews exceed the declaration & A plausible wrong session appears contract-compatible \\
Combined stress & Clock, reuse, and window stress combined & Contract following selects a wrong singleton \\
Export-boundary displacement & Candidate moves across an export edge & Accepted evidence is selectively displaced \\
Export-window omission & Intended session is absent from the observed window & Declaration selects a wrong singleton or other rules remain unresolved \\
NAT false-fresh collision & Stale translation appears fresh & NAT-supported declaration points to the wrong session \\
NAT fresh & Current translation and complete support & Safe NAT control \\
NAT known-stale & Staleness is declared & Split safe/unsafe acceptance tests whether the rule uses the declaration effectively \\
Reuse gap & Identifier is reused across separated sessions & Unique observed match can mix sessions \\
TCP termination surface & FIN/RST/tail variants alter exporter termination & Record surfaces may diverge without changing outcomes \\
UDP directionality surface & Threshold/direction variants alter UDP segmentation & Safe outcome control with possible record-surface divergence \\
Unique control & One unambiguous compatible session & Safe unique control \\
\bottomrule
\end{tabularx}
\begin{minipage}{\textwidth}
\footnotesize\itshape\noindent
Notes. NAT, network address translation; TCP, Transmission Control Protocol; UDP, User Datagram Protocol; FIN, TCP finish flag; RST, TCP reset flag.
\end{minipage}
\end{table*}

Mechanism magnitudes were fixed before execution. Each pool contains 24 threat and 24 benign sessions in 120 s slots. Reuse gaps are 0.5, 0.9, 1.1, or 1.5 s. Calibrated clock shifts are 0.1, 0.2, 0.8, or 0.9 s under a 1.0 s declared bound; understated shifts are sampled within 0.05--0.14, 0.15--0.24, 0.26--0.45, or 0.46--0.75 s bands under a 0.25 s bound. In that arm, a same-tuple collision session starts 0.1, 0.2, 0.3, or 0.6 s after the target session, and the drawn skews fall below and above the bound in equal numbers; the collision therefore enters the target's flow record whether or not the skew exceeds the declaration. Export-boundary displacement is sampled over 0.15--2.60 s, with decoy offsets within $\pm0.20$ s. NAT mapping validity runs from 5 s before to 15 s after session start. Nonzero UDP reverse-tail delays use 0.05--0.15, 0.20--0.35, and 0.40--1.20 s bands; the no-tail control has zero delay. These values describe the constructed stress conditions, not operational prevalence.

An \texttt{export\_active\_split} factor was also preregistered. Bounded preregistration dry runs on the executable toolchain showed that this factor was inert, so it was removed before the confirmatory package was frozen. No active-timeout causal effect is estimated or claimed from the retained arms.

\subsection{Truth-blind linkage rules}

\textbf{Tuple unique} accepts only when exactly one record with the observed tuple lies within 0.25 s of the event. \textbf{Nearest time} applies the same filter, selects the temporally nearest candidate, and abstains when that nearest distance is tied. \textbf{Declared contract} follows the pool's declarations by translating the event tuple through the declared NAT mappings and admitting records within the declared clock bound. \textbf{Guarded contract} uses the single declared interval covering the event within the contract clock bound and emits \texttt{CONTRACT\_ABSTAIN} unless that interval's \texttt{freshness\_attestation} equals \texttt{FRESH\_ATTESTED}; otherwise, it applies the same declared-contract candidate logic. The guard reads the public attestation, not an arm-specific hazard label. None of the rules consults packet nonces or private truth.

All four rules operate on the same public quantities. For a threat event $e$ with exported timestamp $t_e$ and directed five-tuple $k(e)$, and for a traffic record $r$ in the pipeline-local table $\mathcal{R}$ with tuple $k(r)$ and exported interval $[a_r, b_r]$, the temporal distance is
\begin{equation}
d(t_e, r) = \max\{a_r - t_e,\; 0,\; t_e - b_r\},
\label{eq:interval-distance}
\end{equation}
which is zero whenever the event falls inside the record interval. Each rule $q$ then forms the candidate set
\begin{equation}
\mathcal{C}_q(e) = \{\, r \in \mathcal{R} : k(r) = \kappa_q(e),\ d(t_e, r) \leq \delta_q \,\}.
\label{eq:candidate-set}
\end{equation}
Tuple unique and nearest time use $\kappa_q(e) = k(e)$ and $\delta_q = 0.25$ s. The two contract rules use the declared clock bound $\beta$ as $\delta_q$ and set $\kappa_q(e) = \nu(e)$, the post-translation tuple of the first declared NAT mapping whose pre-translation tuple equals $k(e)$ and whose validity interval contains $t_e$; when no mapping applies, $\nu(e) = k(e)$. Nearest time then retains, from its candidate set $\mathcal{C}_{\mathrm{NT}}(e)$, the records that attain the smallest distance $d^{*}(e)$ up to a numerical tie tolerance $\epsilon = 10^{-9}$ s,
\begin{equation}
\mathcal{W}(e) = \{\, r \in \mathcal{C}_{\mathrm{NT}}(e) : d(t_e, r) \leq d^{*}(e) + \epsilon \,\}.
\label{eq:nearest-winners}
\end{equation}
An empty candidate set yields \texttt{EMPTY\_UNRESOLVED}. Otherwise, the selection set is $\mathcal{W}(e)$ for nearest time and $\mathcal{C}_q(e)$ for the other rules; a singleton selection set is accepted as the selected record $r^{*}$, and a larger one yields \texttt{MULTIPLE\_ABSTAIN}.

Before any candidate is formed, the guarded rule checks the public interval declarations $\mathcal{I}$ of the pool, where each interval $I$ carries an export window $[w^{-}_{I}, w^{+}_{I}]$ and a freshness attestation $\phi_I$. The intervals that cover the event within the clock bound are
\begin{equation}
\mathcal{I}(e) = \{\, I \in \mathcal{I} : w^{-}_{I} - \beta \leq t_e \leq w^{+}_{I} + \beta \,\}.
\label{eq:guard-intervals}
\end{equation}
The harness requires $|\mathcal{I}(e)| = 1$ and halts with an assertion otherwise, so a missing or ambiguous covering interval cannot enter the results as an abstention. Every generated event has exactly one covering interval by construction, so the rule's behavior for missing or overlapping intervals in a deployment lies outside the tested scope. For $\mathcal{I}(e) = \{I\}$, the guarded rule returns \texttt{CONTRACT\_ABSTAIN} when the attestation $\phi_I$ differs from \texttt{FRESH\_ATTESTED} and the declared-contract decision otherwise. Read together, Eqs.~\eqref{eq:candidate-set} and~\eqref{eq:guard-intervals} show that declared contract differs from tuple unique only through the declared translation and time bound, and that the guard adds an interval-level admission test rather than a record-level check.

For each pool, the frozen feed process selects 2--5 of the 24 pair positions as known-incomplete, using seed-arm-keyed pseudorandom draws. The selected positions alternate between content-unknown and content-correct strata; remaining positions are fresh-attested. The public contract exposes the coarse attestation, whereas the evaluator retains the content stratum. In NAT known-stale, the content-unknown draw explicitly generates a wrong-collision mapping and the content-correct draw a correct mapping; fresh-attested positions alternate mapping states by pair position. Thus feed status and content are jointly constructed in that arm. Outside NAT known-stale, feed positions are selected without consulting the constructed record content or a pair-level hazard label; the design therefore does not target unsafe pairs for preferential rejection. The experiment evaluates the stated feed-eligibility policy under this construction, including the possibility that fresh-attested intervals still contain a hazardous mapping.

These four rules are transparent, auditable baselines for exact filtering, nearest-time selection, declaration following, and declaration-aware rejection. Their purpose is to isolate whether the observable surface contains enough information for the advertised safety behavior.

\subsection{Outcome taxonomy and endpoints}

Private truth is opened only after linkage, allowing the evaluator to classify each decision without exposing packet nonces or session membership to the rules. Each rule decision is then assigned exactly one of six mutually exclusive outcomes:

\begin{itemize}
  \item \texttt{UNIQUE\_CORRECT}: one record is accepted and belongs to the intended session alone;
  \item \texttt{UNIQUE\_MIXED}: one accepted record combines packet evidence from the intended session and at least one other session;
  \item \texttt{UNIQUE\_WRONG}: one accepted record contains no packet evidence from the intended session;
  \item \texttt{EMPTY\_UNRESOLVED}: no candidate record survives the rule's tuple and time filter;
  \item \texttt{MULTIPLE\_ABSTAIN}: more than one record remains in the rule's selection set; and
  \item \texttt{CONTRACT\_ABSTAIN}: the guard rejects because the declared contract fails a safety check.
\end{itemize}

For an accepted record $r^{*}$, let $s(e)$ denote the intended session of event $e$ and $T(r^{*})$ the membership set of $r^{*}$ reconstructed from the private packet ledger as described above. The evaluator assigns
\begin{equation}
y(e) =
\begin{cases}
\texttt{UNIQUE\_CORRECT}, & T(r^{*}) = \{s(e)\},\\
\texttt{UNIQUE\_MIXED}, & s(e) \in T(r^{*}),\ |T(r^{*})| > 1,\\
\texttt{UNIQUE\_WRONG}, & s(e) \notin T(r^{*}).
\end{cases}
\label{eq:outcome-class}
\end{equation}
Membership of the intended session is tested before mixture, so a record assembled only from other sessions is wrong rather than mixed, and the assigned branch depends only on the private membership of $r^{*}$, not on how many candidates the rule observed.

The co-primary endpoints are unsafe acceptance among all pairs, unsafe acceptance among accepted pairs, and correct-singleton coverage among resolvable pairs. Unsafe acceptance counts \texttt{UNIQUE\_MIXED} and \texttt{UNIQUE\_WRONG}. A pair is resolvable only if the intended session survives export as exactly one tuple-compatible record within the frozen 0.25 s evaluator window and that record is not mixed. Formally, let $\mathcal{C}^{*}(e)$ contain the records whose tuple equals the private post-translation tuple $k^{*}(e)$ and whose distance from the private event time $\tau_e$ under Eq.~\eqref{eq:interval-distance} does not exceed that window; neither quantity is visible to the rules. Resolvability is then
\begin{equation}
\rho(e) =
\begin{cases}
1, & \mathcal{C}^{*}(e) = \{r\} \text{ and } T(r) = \{s(e)\},\\
0, & \text{otherwise}.
\end{cases}
\label{eq:resolvable}
\end{equation}
Accepted outcomes are \texttt{UNIQUE\_CORRECT}, \texttt{UNIQUE\_MIXED}, or \texttt{UNIQUE\_WRONG}; a wrong accepted singleton can therefore occur when the intended session is not resolvable, so the accepted denominator can exceed the resolvable denominator.

Within one arm-rule-engine-pipeline cell of $N$ pairs, let the indicators $a_i$, $u_i$, $c_i \in \{0, 1\}$ mark whether the decision for pair $i$ is accepted, unsafe, or correct, and let $\rho_i = \rho(e_i)$. The three rates are
\begin{equation}
\begin{aligned}
\hat{p}_{\mathrm{all}} &= \frac{1}{N} \sum_{i=1}^{N} u_i,\\
\hat{p}_{\mathrm{acc}} &= \frac{\sum_{i} u_i}{\sum_{i} a_i},\\
\hat{c}_{\mathrm{res}} &= \frac{\sum_{i} c_i \rho_i}{\sum_{i} \rho_i}.
\end{aligned}
\label{eq:rates}
\end{equation}
Only correct decisions on resolvable pairs enter the coverage numerator, so a correct acceptance on an unresolvable pair changes neither term of $\hat{c}_{\mathrm{res}}$. Denominators accompany every reported rate. A structurally empty denominator is reported as undefined, never as zero. The remaining two preregistered primary endpoints are six-way outcome divergence and F1-F2 record-surface divergence; their comparison units and bounds are defined in Section~\ref{sec:implementation-diversity}.

\section{Experimental Design}
\label{sec:experimental-design}

\subsection{Factorial allocation and controls}

The experimental matrix is balanced over 12 fixed seeds and 12 arms. Each seed-arm pool contains 24 generator-side pairs whose packet truth is established before any telemetry tool runs. Every pool is then processed by both fixed Suricata versions and both flow pipelines, after which all four linkage rules are evaluated. This crossed execution yields 192 arm-rule-version-pipeline endpoint cells. Each cell contains 288 unique pairs, and each arm contains the same number of pairs under every rule and tested surface combination. The balanced matrix permits exact reconciliation without weighting unequal cells.

Four of the arms are safe controls with distinct purposes. Clock calibrated checks a correct time declaration; NAT fresh checks a current translation with complete support; UDP directionality includes a no-perturbation level alongside three sessionization surfaces; and unique control supplies one unambiguous compatible session. Unsafe arms are not treated as interchangeable replicates. Each encodes a specific falsifiable mechanism, including understated clock tolerance, identifier reuse, missing export content, stale or false-fresh NAT state, and record displacement at an export boundary. TCP and UDP surface arms additionally vary exporter segmentation while holding the scientific outcome target fixed.

The execution order and data flow prevent packet truth from influencing linkage. Public artifacts contain only the contract and exported records. Private nonces, membership, and packet provenance remain in evaluator-only files. Linkage rules produce their candidate sets and selections before the evaluator attaches a six-way truth category. This ordering makes a unique mixed record observable as an error without giving the rule access to the feature that would trivially resolve it. It also separates a rule's abstention decision from the post hoc label assigned to that decision.

\subsection{Analysis units and decision rules}

All exact arm counts use generator-side pairs. Engine and pipeline repeats are implementation checks, not additional independent observations. The primary comparison between declared and guarded contracts is therefore descriptive and paired at the constructed arm level. Residual unsafe acceptance is reported alongside correct-singleton coverage, with the accepted and resolvable denominators shown explicitly. A guard is not interpreted as safer merely because its total acceptance decreases. Evidence for a safety improvement would require a preferential reduction of mixed or wrong accepted cases relative to the correct cases removed.

Multiplicity is a separate diagnostic endpoint. The study records whether ambiguity becomes visible as \texttt{MULTIPLE\_ABSTAIN}, becomes invisible as one mixed or wrong singleton, or produces an empty unresolved set. This distinction prevents empty-set rejection from being conflated with successful ambiguity detection. It also prevents structurally undefined rates from being encoded as zero. Unsafe acceptance among accepted cases is undefined when no pair is accepted, and correct-singleton coverage is undefined when no pair is resolvable.

Confirmatory summaries are exact counts and the preregistered zero-divergence bounds. The descriptive seed-cluster bootstrap estimates the variability of rate endpoints under resampling of the 12 seed clusters but does not replace exact counts or establish equivalence. No multiple-comparison adjustment is used to promote individual arms into population claims; arm-level results describe the constructed mechanisms. The nonclosing conservative cluster bound limits the strongest implementation-equivalence statement even when lower-level pair and leave-one-seed-out bounds are below 0.05.

\subsection{Implementation-diversity and equivalence analyses}
\label{sec:implementation-diversity}

Outcome divergence compares the six-way classifications returned under engine/pipeline changes. Selected-record semantic identity is the private generator-session membership set of the selected pipeline-local traffic record; no selection is represented by the empty set. Comparisons use exact set equality, align the same generator-side pair by \texttt{pool\_id} plus private \texttt{nonce}, and are made within each linkage-rule and engine or pipeline cell. Pipeline-local \texttt{selected\_traffic\_id} strings are assigned separately within F1 and F2 tables and are therefore reported only as a bookkeeping diagnostic, not as a shared semantic identifier. A pair-level summary collapses the eight rule-engine F1-F2 cells for each of the 3,456 pairs; the 27,648 cell comparisons are diagnostic repetitions. Record-surface divergence compares \texttt{target\_record\_count}, \texttt{target\_record\_mixed}, and the normalized distance, start, and end times emitted by F1 and F2 before linkage, with an absolute 1 ms tolerance on the three time fields. The distinction prevents outcome agreement from being misreported as byte-level, surface-level, or semantic selected-record agreement.

For zero observed outcome divergences, the preregistered analysis reports a one-sided 95\% Clopper-Pearson upper bound for each individual surface level and a leave-one-seed-out bound within that level, compared with a 0.05 margin. These binomial bounds are exact conditional on independent pair-level trials; that condition is not established by unique pair identifiers. Pairs within a seed share generation structure, and removing one seed leaves that dependence in the remaining clusters. The pair-level calculations are therefore reported as conditional diagnostics alongside a conservative seed-cluster worst-case bound, not as a substitute for cluster-level evidence. Surface levels are not pooled. Observed agreement and equivalence below the margin are reported separately.

\subsection{Descriptive seed-cluster bootstrap}

A post-observation disclosure records that the frozen bootstrap plan was executed after the exact full-run results were available, without changing the plan, configuration, or result-independent seed. The bootstrap resamples the 12 seed clusters with replacement for 10,000 replicates. It is descriptive, not confirmatory, and retains all structurally undefined cells and degenerate point intervals. The computation used CPython 3.12.7 and MT19937 on Windows 11; its plan digest begins with \texttt{92F0CE34}.

\subsection{Run control and integrity}

The confirmatory run began from the frozen preregistered package after an isolated advisory pre-run review. Two infrastructure-gated executions stopped before analysis completion, one before invocation 1 and one after 12 of 576 invocations, and their outputs were excluded. The rerun restarted at invocation 1 without reusing earlier raw results. A subsequent Windows path-length error affected only the release export, which wrote 11 public-input pools and no endpoint, aggregate, or private-truth output. The outcome-blind correction changed path handling only. The stopped executions, exclusion rule, and correction are preserved in the execution ledger.

SHA-256 verification covers 864 raw files and 731 frozen analysis outputs in the final chain. A machine-readable evidence manifest binds the preregistration, execution record, 55,296-row decision table, private truth, bootstrap output, and independent validation. The lexical leakage screen flagged six instances of the substring \texttt{arm} within three distinct Base64-encoded Community-ID values. Schema-aware inspection localized all six to encoded field content and found no experimental-label field in the public inputs. Both the initial screen result and its adjudication remain bound in the evidence manifest. Sequence-number completeness was outside the analysis.

During the preparation of this work, the authors used OpenAI ChatGPT Codex and Anthropic Claude Code for code-drafting and validation support, English-language editing, LaTeX formatting, compliance checks, and isolated advisory audits. AI-generated audit findings and quality-check recommendations were treated as advisory; the authors checked the cited evidence, approved substantive revisions, and verified the final content. No restricted row-level data were shared with external AI services. The authors take full responsibility for the article.

\begin{table*}[t]
\caption{Exact declared-contract and guarded-contract outcomes per arm over 288 unique generator-side pairs.}
\label{tab:primary-outcomes}
\centering
\fontsize{8}{9}\selectfont
\begin{tabularx}{\textwidth}{@{}p{0.2515\textwidth}p{0.2635\textwidth}X@{}}
\toprule
Arm & Declared contract & Guarded contract \\
\midrule
Clock calibrated & 288 correct & 253 correct; 35 contract abstentions \\
Clock-understated collision & 288 mixed & 248 mixed; 40 contract abstentions \\
Combined stress & 288 wrong & 250 wrong; 38 contract abstentions \\
Export-boundary displacement & 15 correct; 74 mixed; 199 unresolved & 11 correct; 64 mixed; 176 unresolved; 37 contract abstentions \\
Export-window omission & 18 wrong; 270 unresolved & 13 wrong; 237 unresolved; 38 contract abstentions \\
NAT false-fresh collision & 288 wrong & 241 wrong; 47 contract abstentions \\
NAT fresh & 288 correct & 245 correct; 43 contract abstentions \\
NAT known-stale & 146 correct; 142 wrong & 126 correct; 114 wrong; 48 contract abstentions \\
Reuse gap & 288 mixed & 248 mixed; 40 contract abstentions \\
TCP termination surface & 144 correct; 144 unresolved & 122 correct; 120 unresolved; 46 contract abstentions \\
UDP directionality surface & 288 correct & 245 correct; 43 contract abstentions \\
Unique control & 288 correct & 246 correct; 42 contract abstentions \\
\bottomrule
\end{tabularx}
\begin{minipage}{\textwidth}
\footnotesize\itshape\noindent
Notes. NAT, network address translation; TCP, Transmission Control Protocol; UDP, User Datagram Protocol.
\end{minipage}
\end{table*}

\section{Results}
\label{sec:results}

\subsection{Completion and silent singleton failure}

All 576 invocations completed and all 3,456 generator-side pairs entered analysis. Across 192 arm-rule-engine-pipeline cells, \texttt{MULTIPLE\_ABSTAIN} occurred zero times. Thus, none of the tested unsafe mechanisms advertised itself through observed multiplicity. When a rule failed, it generally failed as a unique accepted singleton or as an empty unresolved set.

The primary declared-contract and guarded-contract outcomes appear in Table~\ref{tab:primary-outcomes}. Counts are per arm over 288 unique pairs and are identical across the four engine/pipeline combinations at the outcome level. The safe controls are important because declared-contract linkage is fully correct in clock-calibrated, NAT-fresh, UDP-sessionization, and unique-control arms. The same rule is fully mixed in clock-understated collision and reuse-gap arms, fully wrong in combined stress and NAT false-fresh collision, returns 18 wrong and 270 unresolved outcomes under export-window omission, and is partly unsafe in export-boundary displacement and NAT known-stale.

Tuple-unique and nearest-time rules match each other at the outcome-count level in every arm. They return 144 correct and 144 unresolved cases in the clock-calibrated and TCP-sessionization arms, 288 correct cases in UDP sessionization and the unique control, 288 mixed cases in the two collision/reuse arms, and 288 unresolved cases in combined stress and the NAT arms. Under export-window omission they return 18 wrong and 270 unresolved outcomes. In export-boundary displacement they reproduce the declared rule's 15 correct, 74 mixed, and 199 unresolved outcomes. Their abstention by emptiness avoids some wrong declarations but does not prevent mixed singletons where the observed tuple itself is insufficient.

\subsection{Safety-coverage behavior of the tested declaration-aware guard}

The guard's primary safety endpoint is unsafe acceptance among accepted cases. In five unsafe arms (clock-understated collision, combined stress, export-window omission, NAT false-fresh collision, and reuse gap), that rate remains 1.0. Once all declared-rule acceptances in an arm are unsafe, any nonempty accepted subset retains that rate; the guard's retained and rejected counts show its behavior in those arms. In NAT known-stale the observed rate changes from 142/288 (0.493) to 114/240 (0.475). In export-boundary displacement it changes from 74/89 (0.831) to 64/75 (0.853), because the guard removes accepted cases without preferentially removing mixed ones. These paired descriptive changes characterize the frozen feed policy rather than establish a general safety effect.

\begin{figure*}[t]
\centering
\includegraphics[width=0.90\textwidth]{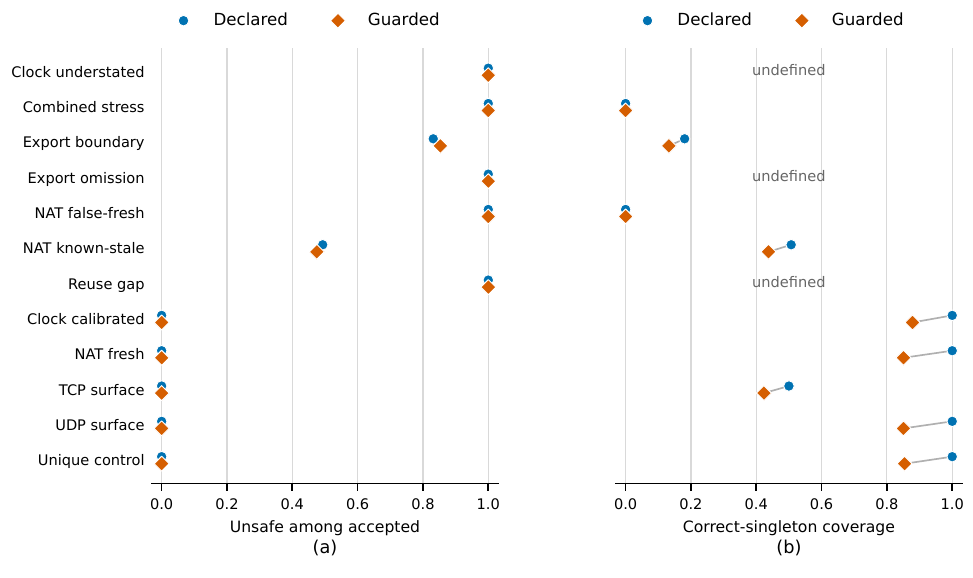}
\caption{Safety and coverage of declared and guarded linkage.}
\label{fig:guard-safety-coverage}
\end{figure*}

Coverage loss is visible in both safe and unsafe settings. Relative to the declared rule, the guard loses 42 of 288 correct cases in the unique control, 22 of 144 correct cases on the TCP termination surface, and 20 of 146 correct cases in NAT known-stale. Across the study, the guard emits 497 \texttt{CONTRACT\_ABSTAIN} outcomes; 206 of them (41.4\%) occur on content-correct pair-level feed draws. A distinct feed-process stratum contains 494 \texttt{KNOWN\_INCOMPLETE} pair-level draws, of which 281 are content-unknown and 213 are content-correct. The sets overlap in 477 cases: 17 known-incomplete draws do not trigger guard abstention, while 20 guard abstentions arise outside that stratum. Both discrepancies are confined to the TCP termination surface and reflect the difference between pair-level feed draws and the interval containing the exported event timestamp. These counts are conditioned on the 2--5-draw construction described in Methodology and do not estimate incomplete-feed prevalence. The endpoint measures abstention cost and residual accepted-case risk under that feed process, including its explicit coupling to NAT content. The two panels make this distinction explicit, with Figure~\ref{fig:guard-safety-coverage}(a) comparing unsafe acceptance among accepted pairs and Figure~\ref{fig:guard-safety-coverage}(b) comparing correct-singleton coverage among resolvable pairs.

The paired markers show clear leftward movement in correct-singleton coverage for safe controls and small accepted-case risk changes in the two partially unsafe arms. In five fully unsafe accepted-case arms, the declared and guarded markers coincide at 1.0 because all retained acceptances remain unsafe. The coverage panel and exact counts distinguish how many correct cases are lost and how many unsafe cases survive this feed-eligibility check.

Export-boundary displacement includes four balanced allocation strata, each with 72 pairs. The declared rule's accepted unsafe rates are 17/20 (0.850), 21/27 (0.778), 15/19 (0.789), and 21/23 (0.913) from stratum 0 through stratum 3. Each stratum samples displacement from the same frozen range; the strata do not define ordered doses and cannot support a dose-response claim. Accepted-case risk remains high within each allocation stratum under this construction.

\subsection{Outcome agreement can conceal surface disagreement}

All 3,456 unique generator-side pairs retain the same six-way outcome. The diagnostic expansion contains 13,824 pair-rule groups and 27,648 outcome comparisons, with zero divergence. Cross-pipeline selected-record generator-session membership also has zero divergence in 27,648 rule-engine comparisons, and the additional 27,648 within-pipeline Suricata-version checks are likewise divergence-free. Exact pipeline-local record labels differ in 16,506 cross-pipeline comparisons and in at least one cell for 2,809 of 3,456 pairs (81.3\%), but those labels are assigned independently inside the F1 and F2 tables and are not cross-pipeline semantic identifiers. Their inequality is therefore a bookkeeping diagnostic rather than evidence of different selected generator sessions.

At the pre-linkage record surface, F1 and F2 diverge in 432 of 3,456 pairs (12.5\% of the balanced full design), exclusively in the two 288-pair TCP and UDP sessionization arms. Those are the only arms with the paired F1 1 s active-timeout and F2 1 s maximum-lifetime profile, so the observed divergence is localized to the designed sessionization stress rather than a study-wide exporter default. Within those arms, the rate is 432/576 (75\%): three TCP and three UDP surface levels diverge in all 72 pairs, while the two control levels diverge in 0/72, as detailed in Table~\ref{tab:surface}.

\begin{table}[!htbp]
\caption{Sessionization-level divergence.}
\label{tab:surface}
\centering
\footnotesize
\begingroup
\setlength{\tabcolsep}{2pt}
\begin{tabular*}{\columnwidth}{@{\extracolsep{\fill}}lcc@{}}
\toprule
Surface level & Record divergence & Outcome divergence \\
\midrule
TCP EOF without FIN & 72/72 & 0/72 \\
TCP FIN reverse tail & 72/72 & 0/72 \\
TCP RST reverse tail & 72/72 & 0/72 \\
TCP FIN forward last & 0/72 & 0/72 \\
UDP subthreshold & 72/72 & 0/72 \\
UDP suprathreshold & 72/72 & 0/72 \\
UDP threshold crossing & 72/72 & 0/72 \\
UDP none & 0/72 & 0/72 \\
\bottomrule
\end{tabular*}
\endgroup
\begin{minipage}{\columnwidth}
\footnotesize\itshape\noindent
Notes. TCP, Transmission Control Protocol; UDP, User Datagram Protocol; EOF, end of file; FIN, TCP finish flag; RST, TCP reset flag.
\end{minipage}
\end{table}

In every divergent pair the difference lies in the target record's end time, which F2 reports later than F1; the event-record distance also changes at the TCP EOF-without-FIN and RST-reverse-tail levels (144 pairs), whereas record count, the mixed flag, and start time never differ. Outcome divergence remains 0/72 at every level. Record, packet, byte, and error accounting is conserved in all 144 F2 pools after applying the known sequence-counter offset; this is a transport-bookkeeping check, not evidence that export content is complete.

Within each individual 72-pair surface level, the conditional one-sided 95\% binomial upper bound for zero outcome divergences is 0.0408. The corresponding leave-one-seed-out calculation uses 66 pairs within one level and has a largest upper bound of 0.0444. Both are numerically below 0.05, but their pair-independence assumption is not established by this clustered design; they are not pooled across levels or treated as unconditional equivalence evidence. The conservative seed-cluster worst-case bound is 0.2209 and does not establish equivalence below 0.05. The direct finding is exact outcome agreement in the tested construction alongside the record-surface differences above.

\begin{figure*}[t]
\centering
\includegraphics[width=0.90\textwidth]{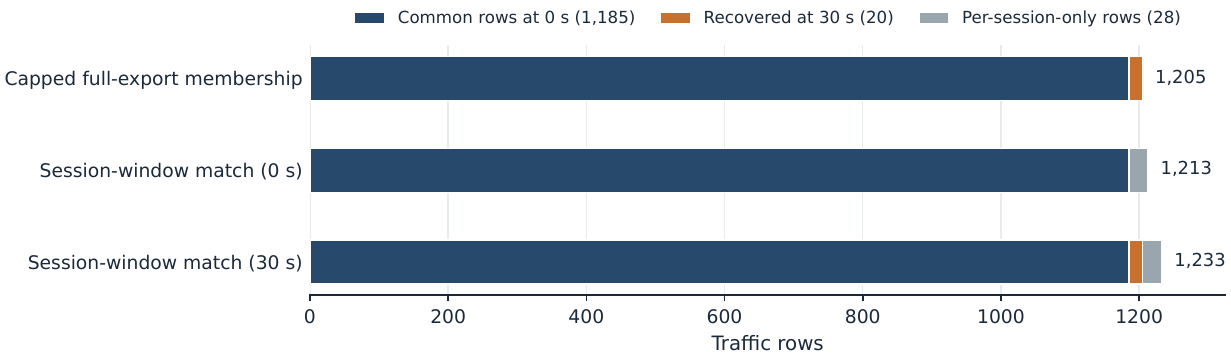}
\caption{Exact operational linkage sets under capped-export and session-window scope.}
\label{fig:operational-linkage}
\end{figure*}

\subsection{Descriptive bootstrap resolution}

The seed-cluster bootstrap preserves the exact qualitative findings but also exposes design-limited cells. For declared-contract linkage in export-boundary displacement under T1/F1, unsafe acceptance among all 288 pairs is 74/288=0.257 with a descriptive 95\% interval of [0.222, 0.295]; unsafe acceptance among the 89 accepted pairs is 74/89=0.831 with [0.767, 0.896]; correct coverage among 83 resolvable pairs is 15/83=0.181 with [0.107, 0.250]. In NAT known-stale, correct coverage is 146/288=0.507 with [0.486, 0.528], while unsafe acceptance is 142/288=0.493 with [0.472, 0.514].

Forty-eight coverage cells and 32 unsafe-among-accepted cells are structurally undefined because their denominator is zero in every seed. Another 372 intervals collapse to a point because the construction produces no seed variation. These are design properties, not evidence of high precision. The bootstrap is accordingly descriptive and cannot repair the 12-cluster limitation or the nonclosing cluster-equivalence bound.

\subsection{Operational and public-testbed triangulation}
\label{sec:triangulation}

The controlled mechanisms were motivated by an audit of one enterprise firewall. It examined 1,048,576 capped traffic rows and 186,271 threat rows; 7,987 threat events fell inside the traffic window, and 6,704 of them lacked usable identifiers. Full-export identifier membership marked 19,311 traffic rows. Within the capped traffic export, the corresponding identifier-membership set contained 1,205 rows; namespace- and session-time-aware linkage accepted 1,213 rows at zero tolerance and 1,233 with a 30 s allowance. The exact-set reconciliation in Figure~\ref{fig:operational-linkage} shows why those totals differ: 1,185 rows are common to the zero-tolerance target and capped-export identifier membership, 20 are recovered by the 30 s allowance, and 28 belong only to the per-session target. The per-session-only rows lie inside the capped traffic export, but the threat events sharing their identifiers fall outside the global traffic window used to build capped-export identifier membership.

These operational quantities demonstrate that export scope and timing materially alter a derived label even before any detector is trained. They do not supply packet-level adjudication, identify which controlled arm occurred in production, or estimate a production error rate. Their role is to establish a real data-engineering setting in which the experiment's observation-contract mechanisms matter.

A separate AIT testbed stress test screened 306,635 Suricata alerts across eight testbeds and produced 133,248 unique exact references \cite{refLandauer2024AITADS}. With 25\% injected identifier reuse, the identifier-only false-link rate reached 0.305, while the time/tuple comparator retained zero false links in the constructed reference. Missing identifiers and 25\% export retention reduced coverage through rejection. Because the exact reference and comparator share tuple and timing fields, this is mechanism evidence rather than an independent test of the present study's rules.

The operational, AIT, and observability-contract domains are not pooled. The first exposes export asymmetry without packet truth; the second supplies public-testbed reuse and retention stress; the third provides packet-level truth, factorial control, and exporter-stage diversity within one downstream collection and decoding family. Across these distinct evidence layers, exported-table uniqueness remains insufficient to establish session identity.

\section{Discussion}
\label{sec:discussion}

\subsection{Unique output is not unique truth}

The most important result is the complete absence of multiplicity abstention. Every unsafe mechanism that produced an accepted result could appear as a unique singleton. A pipeline that audits only candidate count would therefore pass the very cases that packet-level truth marks as mixed or wrong. This explains why deterministic reproducibility is insufficient. The same observation contract can reproduce the same erroneous singleton indefinitely. Classical and Bayesian linkage frameworks treat uncertainty as part of the correspondence decision, not as a property that disappears when one candidate survives filtering \cite{refFellegiSunter1969,refSadinle2017}. The experiment supplies a network-systems counterexample to the stronger shortcut that observed singleton status implies certain identity.

Distinguishing \texttt{UNIQUE\_MIXED} from \texttt{UNIQUE\_WRONG} is operationally useful. A wrong record's membership set excludes the intended session; a mixed record aggregates packets of the intended session and at least one other session under a single flow key. Both are unsafe for label construction, but mixed records are especially difficult to detect after aggregation because each individual field can look plausible. The taxonomy renders that internal inconsistency measurable and preserves its distinction from wrong-session selection. It is also consistent with logical entity-resolution and incomplete-information perspectives in which a repaired or available record need not be entailed by every admissible completion \cite{refBienvenu2023Replace,refRazniewski2011Completeness}.

\subsection{What the interval-freshness guard can establish}

The guard observes the interval-level \texttt{freshness\_attestation}, not a validated case-level hazard indicator. Feed status is constructed across arms and is explicitly coupled to mapping correctness in NAT known-stale. The comparison therefore measures the information content and cost of this particular feed-eligibility policy. Outside the constructed NAT coupling, random feed selection supplies no hazard-specific reason to expect preferential rejection.

When every declared-rule acceptance is unsafe, the unchanged 1.0 rate follows from retaining a nonempty subset; it is the retained unsafe count, together with correct coverage lost elsewhere, that describes the policy's behavior. Even in NAT known-stale, where the attestation is coupled to mapping correctness, the 48 guard abstentions removed 28 of the 142 wrong and 20 of the 146 correct acceptances, so the attestation reached only a minority of the hazardous mappings. In export-boundary displacement, the observed subset has a higher unsafe fraction despite fewer unsafe acceptances. Extensible export and transport standards permit heterogeneous fields and implementations \cite{refRFC7011,refRFC5424}; the experiment shows why a coarse declaration needs case-relevant semantics before it can justify a same-session decision.

These findings motivate guards whose evidence can distinguish the specific sessions at risk. Candidate mechanisms include cryptographically or causally bound session identity, sufficiently precise packet-to-record provenance, or a separately justified certain-answer criterion. Their value would need to be tested through preferential rejection of unsafe links at comparable correct coverage. The present result supplies a reproducible reference point for that comparison by exposing both the surviving unsafe decisions and the cost of coarse feed-level rejection.

\subsection{Implementation agreement has layers}

Zero outcome and selected generator-session divergence across engines and pipelines is encouraging for the study's categorical conclusions. Yet 12.5\% full-design record-surface divergence shows why that equality must not be promoted to record-surface identity. The 16,506/27,648 inequalities between pipeline-local selected-record labels are retained only as a bookkeeping diagnostic because the label namespaces are not shared. Two exporters can close the same record at different times and still select records with the same generator-session membership and land in the same truth category. Reproducibility reports should therefore name the layer being compared: bytes, records, selected generator-session membership, pipeline-local labels, or scientific outcome. This layered report extends reproducible-experiment and maintainable-dataset principles from artifacts and workflows to the semantic level at which two implementations are said to agree \cite{refStubbe2025Reproducible,refLandauer2023Maintainable}.

The uncertainty analysis reinforces that discipline. The small pair-level and leave-one-seed-out bounds depend on treating pairs as independent binomial trials; leaving one seed out does not remove shared generation structure from the others. The seed-cluster bound remains above 0.05. Thus exact agreement is a reproducible observation in this 12-seed construction, while an equivalence claim below that margin requires stronger evidence. More independently generated clusters and broader implementation families would address different parts of that evidence gap.

\subsection{Relation to adjacent security research}

Flow anomaly detection and false-negative research usually asks whether a sensing pipeline exposes sufficient evidence for detection \cite{refDuffield2009,refSperotto2010,refFicke2019}. Data-driven NIDS surveys, realistic IoT/IIoT corpora, and recent flow-detection studies have widened the available representations and model families \cite{refChouJiang2021,refFerrag2022EdgeIIoTset,refToure2024ZeroDayComNet,refTelikani2024CostSensitiveIoT,refZoppi2024}. Ficke et al.'s tuple-interval mapping supported a successful root-cause analysis; the present packet-owner labels show why the mapping itself must also be audited. Two records can be individually valid products of their pipelines while their inferred correspondence is invalid. Improving a downstream classifier cannot restore the missing relationship because the classifier receives the already joined unit. The controlled arms make this upstream validity boundary reproducible before detector evaluation begins.

Event-case and SIEM systems are closer in purpose because they explicitly combine heterogeneous records and can represent uncertain assignments \cite{refHelalAwad2020,refPegoraro2022UncertainCase,refBayomie2022EventCase,refKotenko2022EventCorrelation,refLee2022SIERRA}. Integrated SIEM pipelines and recent multi-step event-correlation systems extend that capability toward live analysis, anomaly detection, and attack-sequence reconstruction \cite{refMuhammad2023SIEMIDS,refSebbar2023SDNSIEM,refPage2024SIEMPlus,refShaukat2026EventLog}. Their benefits remain compatible with the findings here, but the full run quantifies a boundary that model confidence alone cannot establish. Observed multiplicity never exposed the unsafe cases, and the declaration-aware guard left five arm-level unsafe-acceptance rates at 1.0. A correlation graph can therefore preserve an upstream false edge with complete computational reproducibility. The six-way taxonomy keeps unresolved and abstained cases explicit and prevents a mixed singleton from being counted as an ordinary linked event.

The result also sharpens evaluation and dataset-quality warnings. Asad et al. showed that alert-identity definitions change measured cross-tool overlap, and Binette et al. cautioned that biased evaluation can reverse entity-resolution rankings \cite{refAsad2024IDSDiversity,refBinette2024EntityResolutionEvaluation}. Here, all 3,456 pairs retain the same categorical outcome and selected generator-session membership across the tested implementations, while 432 pairs expose different pre-linkage record surfaces. Agreement is therefore real at two layers and absent at a third. Noisy-label, curation, and contamination studies show why the distinction matters \cite{refCroft2022NoisyLabels,refTran2022DataCuration,refMedinaArco2024Contaminated}. Silent mixed-record linkage can assemble a response unit that never existed at packet level. Cross-dataset evaluation remains necessary \cite{refApruzzese2022CrossEval,refCantone2024CrossDataset,refVerkerken2021Generalization}, but it should follow identity validation within each dataset.

\subsection{Implications for telemetry export and security-data engineering}

\begin{table*}[t]
\caption{Tested mechanisms, their silent symptoms, and export or collection information that could disambiguate the join.}
\label{tab:export-information}
\centering
\footnotesize
\begin{tabularx}{\textwidth}{p{0.22\textwidth}p{0.32\textwidth}X}
\toprule
Mechanism & Silent symptom in this study & Export or collection information that could disambiguate the join \\
\midrule
Identifier reuse within exporter timeouts & Unique record that aggregates two sessions (reuse gap) & Session-incarnation boundary in the record, such as termination on a new connection start \\
Understated clock declaration with a same-tuple collision & Contract-compatible mixed record (clock-understated collision) & Per-source clock-quality statement together with a session-incarnation boundary \\
Stale or false-fresh NAT state & Wrong singleton accepted through a declared mapping & Validity interval of the mapping bound to the translated record \\
Export-window omission or boundary displacement & Wrong singleton under omission and mixed singleton under displacement, beside unresolved cases & Declared completeness of each export window \\
Sessionization policy & Identical outcome with a different record end time & Exporter timeout settings and end reason reported with each record \\
\bottomrule
\end{tabularx}
\begin{minipage}{\textwidth}
\footnotesize\itshape\noindent
Notes. The right column lists information whose effect on linkage was not tested in this study. NAT, network address translation.
\end{minipage}
\end{table*}

Security-data pipelines should treat linkage contracts as auditable evidence, not as trusted metadata. For the mechanisms examined here, a dataset release or evaluation should state identifier namespace, reuse behavior, event and record time semantics, export-window scope, NAT freshness, candidate multiplicity, and sessionization policy. It should also preserve unresolved and abstained cases instead of silently mapping them to a negative class. Public telemetry datasets should distinguish packet truth, public observation surfaces, rule outputs, and evaluator-only annotations. For restricted operational data, an aggregate audit can still publish counts, denominators, hashes, and rejection reasons without releasing sensitive rows. This checklist connects the tested failures to information that network-management systems can expose and audit at their telemetry interfaces, with adequacy assessed against the intended linkage task. The mapping in Table~\ref{tab:export-information} links each tested mechanism to its silent symptom and to export or collection information that could disambiguate the join; it is an implication of the measured failures rather than a tested remedy.

Some of this information already has a standard carrier. Syslog lets an originator state whether it is synchronized and how accurate it believes its time to be through the timeQuality structured data element \cite{refRFC5424}. Such a statement bounds timing uncertainty but does not identify sessions; in the clock-understated arm, the collision session entered the target record whether or not the drawn skew exceeded the declaration. For identifier reuse, terminating a flow record when a new connection starts, as \v{S}pa\v{c}ek et al. did with a second SYN for web traffic \cite{refSpacek2022EventFlow}, targets the mechanism behind the TCP reuse-gap arm without changing the record format. Neither this remedy nor the remaining rows were tested here, so their value for linkage is a hypothesis that the regression tests described next can examine.

The controlled test suite supplies regression tests for these properties. A system can run its exporter or correlator against the same truth-known arms and report six-way outcomes, unsafe acceptance, correct coverage, and surface divergence. The result is diagnostic. Passing these arms does not establish correctness on untested mechanisms, but failing an arm identifies a concrete observation contract that the system cannot safely resolve. A practical release should additionally report the exact tool configuration, frozen input hashes, stopped executions, retry criteria, and validator adjudications. These details make the evidentiary path behind a clean summary inspectable.

\subsection{Limitations}
\label{sec:limitations}

The primary evidence is designed to identify controlled mechanism behavior, establishing that the tested failures can occur and measuring how the linkage rules respond under fixed observation contracts. Production prevalence, causal frequency, and expected loss require operational sampling and are outside these endpoints. The implementation comparison covers two fixed versions within one threat-engine family and two exporter stages whose flow surfaces share the \texttt{nfdump} collection and decoding suite (\texttt{nfcapd}/\texttt{nfdump}); its conclusions therefore concern the tested configurations. The 12 seeds provide repeated construction but only 12 clusters, leaving the conservative cluster bound wide. The row-order permutation screen returned $p=1.0$ under the preregistered $|r_{\mathrm{s}}|\leq0.10$ construction ceiling, where $r_{\mathrm{s}}$ is the rank correlation between assigned record-ID order and original source-row order within each public threat or traffic table; this supports construction conformance rather than general order independence. The descriptive bootstrap characterizes seed-cluster variability, while its degenerate intervals identify design constants rather than population precision.

These frozen contracts cover selected clock, NAT, window, reuse, and sessionization mechanisms. Fragmentation, retransmission, asymmetric routing, richer clock-drift processes, multi-device namespaces, sampling, packet loss, encrypted metadata, and vendor-specific enrichment define explicit extension targets. The tested guard operates on interval-level \texttt{freshness\_attestation}; the arm-specific NAT and export-window hazard labels used to construct the mechanisms are outside its input. The independent validator recomputes every decision and endpoint from the frozen private truth, and the exporter packet-count check adds a second-source consistency test of record membership; the generator truth and evaluators could still share implementation defects. Preserving both the lexical-screen result and its schema-aware adjudication makes the validation boundary transparent; additional leakage paths remain explicit extension targets.

The secondary layers add operational and public-testbed evidence for mechanism plausibility rather than external rate validation. The firewall audit covers one organization, one firewall, and a capped 46 min 34 s traffic window without packet-level adjudication; confidentiality also prevents independent release of its raw telemetry. The AIT stress test shares tuple/time fields between its exact reference and comparator. Consequently, the exact controlled rates remain specific to the generated study, while the secondary domains show that reuse and export-window sensitivity arise in distinct data settings.

\section{Conclusion}
\label{sec:conclusion}

By placing packet truth before export and linkage, this study makes a normally hidden validity failure directly falsifiable. A unique telemetry match can be mixed or wrong even when the tested implementations agree on the outcome. Across 3,456 generator-side pairs and 576 toolchain invocations, declared-contract linkage accepts unsafe singletons under reuse, clock, NAT, and export-window stresses, and multiplicity abstention never fires. The interval-freshness guard leaves unsafe acceptances while losing correct coverage under the constructed feed process. The six-way taxonomy, safety-coverage analysis, and layered implementation audit expose where observed uniqueness, selected-session agreement, and record-surface agreement diverge. Exact outcome agreement is supported for the tested configurations; the conditional pair-level calculations and nonclosing seed-cluster bound do not establish population equivalence. Unique observed linkage should therefore be treated as a hypothesis supported by an explicit observation contract, not as ground truth.

Operationally, exporter, collector, and correlator configurations can be checked against the same truth-known arms before deployment, and dataset builders should preserve candidate multiplicity, unresolved cases, contract-triggered abstentions, and the provenance needed to distinguish one record from one true session. Evaluators should state the layer at which implementations agree and retain nonclosing bounds rather than promoting lower-level agreement into a population claim. These practices make unsafe certainty testable and prevent a deterministic join from silently defining the scientific target. Explicit session-identity semantics in telemetry interfaces would help downstream consumers assess whether the exported information supports their intended join, complementing the transport and format guarantees already supplied by standards.

Future work should extend the controlled study with additional independently implemented exporters, different threat-engine families, more seed clusters, multi-device namespaces, packet loss, sampling, asymmetric routing, and richer clock-drift processes. It should also compare guarded rules with linkage methods that can justify case-level abstention from surviving evidence. The strongest next step is a multi-product operational study that preserves packet truth, enabling the same session-identity endpoints to be estimated beyond constructed mechanisms.

\section*{CRediT authorship contribution statement}

\textbf{{\"O}zkan Canay:} Conceptualization, Investigation, Methodology, Software, Writing: original draft, Writing: review and editing. \textbf{Cem {\"O}zkurt:} Data curation, Methodology, Supervision, Validation, Writing: review and editing. \textbf{Fatmir Garri:} Data curation, Investigation, Methodology, Software, Validation, Writing: review and editing.

\section*{Data Availability}

The generated study inputs, frozen configurations, public aggregate outputs, validators, figure source, and a SHA-256 release inventory will be archived with the article and in the public audit repository (\url{https://github.com/canay/log-fusion-threat-enrichment}) before publication. Private evaluator outputs are released only where they contain no operational identifiers. Raw firewall telemetry and row-level derived operational data cannot be shared because they contain confidential operational and security-sensitive information; the public release therefore supports exact regeneration of the constructed experiment but not same-data replication of the operational audit. The public AIT source archives are not mirrored; their record URLs, licenses, publisher checksums, and verified local hashes are documented in the public audit repository.

\section*{Ethical and Security Considerations}

The controlled experiment uses generated packet traces and involved no human participants or animals. The secondary firewall exports were used under the institutional permissions obtained for the associated master's thesis, processed in an authorized environment, and reported only through aggregates and non-reversible hashes. Deployment details, addresses, identifiers, and record-level operational data are withheld to protect confidentiality and security.

\section*{Acknowledgments}

This research did not receive any specific grant from funding agencies in the public, commercial, or not-for-profit sectors. No contribution outside the author list requires acknowledgment.

\section*{Declaration of competing interest}

The authors declare that they have no known competing financial interests or personal relationships that could have appeared to influence the work reported in this paper.

\section*{Declaration of Generative AI and AI-Assisted Technologies in the Manuscript Preparation Process}

The use of generative AI tools in the preparation of this work is described in the Experimental Design section under Run control and integrity.

\bibliographystyle{elsarticle-num}
\bibliography{references}

\end{document}